\documentclass[aps,prx,twocolumn,superscriptaddress,longbibliography,floatfix]{revtex4-2}
\usepackage[utf8]{inputenc}
\usepackage{amsmath,amssymb,amsfonts}
\usepackage{graphicx}
\usepackage[protrusion=true,expansion=false]{microtype}
\usepackage[colorlinks=true,citecolor=blue,linkcolor=blue,urlcolor=blue]{hyperref}

\newcommand{\Fbar}{\bar{F}}
\newcommand{\qbar}{\bar{q}}
\newcommand{\bbcode}{$[[72,12,6]]$}

\begin{document}
\title{Streaming Neural Decoding of Quantum LDPC Codes with Delayed Erasures Information}

\author{Ming-Yuan Liang}
\affiliation{Hefei National Laboratory for Physical Science at the Microscale and Department of Modern Physics, University of Science and Technology of China, Hefei 230026, China}
\affiliation{Shanghai Branch, CAS Center for Excellence in Quantum Information and Quantum Physics, University of Science and Technology of China, Shanghai 201315, China}
\affiliation{New Cornerstone Science Laboratory, Shanghai Research Center for Quantum Sciences, Shanghai 201315, China}

\author{Hao-Wen Cheng}
\affiliation{Hefei National Laboratory for Physical Science at the Microscale and Department of Modern Physics, University of Science and Technology of China, Hefei 230026, China}
\affiliation{Shanghai Branch, CAS Center for Excellence in Quantum Information and Quantum Physics, University of Science and Technology of China, Shanghai 201315, China}
\affiliation{New Cornerstone Science Laboratory, Shanghai Research Center for Quantum Sciences, Shanghai 201315, China}

\author{Yu-Hao Deng}
\affiliation{Hefei National Laboratory for Physical Science at the Microscale and Department of Modern Physics, University of Science and Technology of China, Hefei 230026, China}
\affiliation{Shanghai Branch, CAS Center for Excellence in Quantum Information and Quantum Physics, University of Science and Technology of China, Shanghai 201315, China}
\affiliation{New Cornerstone Science Laboratory, Shanghai Research Center for Quantum Sciences, Shanghai 201315, China}

\author{Cheng-Cheng Yu}
\affiliation{Hefei National Laboratory for Physical Science at the Microscale and Department of Modern Physics, University of Science and Technology of China, Hefei 230026, China}
\affiliation{Shanghai Branch, CAS Center for Excellence in Quantum Information and Quantum Physics, University of Science and Technology of China, Shanghai 201315, China}
\affiliation{New Cornerstone Science Laboratory, Shanghai Research Center for Quantum Sciences, Shanghai 201315, China}

\author{Zi-Han Chen}
\affiliation{Hefei National Laboratory for Physical Science at the Microscale and Department of Modern Physics, University of Science and Technology of China, Hefei 230026, China}
\affiliation{Shanghai Branch, CAS Center for Excellence in Quantum Information and Quantum Physics, University of Science and Technology of China, Shanghai 201315, China}
\affiliation{New Cornerstone Science Laboratory, Shanghai Research Center for Quantum Sciences, Shanghai 201315, China}

\author{Chao-Yang Lu}
\affiliation{Hefei National Laboratory for Physical Science at the Microscale and Department of Modern Physics, University of Science and Technology of China, Hefei 230026, China}
\affiliation{Shanghai Branch, CAS Center for Excellence in Quantum Information and Quantum Physics, University of Science and Technology of China, Shanghai 201315, China}
\affiliation{New Cornerstone Science Laboratory, Shanghai Research Center for Quantum Sciences, Shanghai 201315, China}

\author{Jian-Wei Pan}
\affiliation{Hefei National Laboratory for Physical Science at the Microscale and Department of Modern Physics, University of Science and Technology of China, Hefei 230026, China}
\affiliation{Shanghai Branch, CAS Center for Excellence in Quantum Information and Quantum Physics, University of Science and Technology of China, Shanghai 201315, China}
\affiliation{New Cornerstone Science Laboratory, Shanghai Research Center for Quantum Sciences, Shanghai 201315, China}

\begin{abstract}
Atom loss provides a valuable source of error information for fault-tolerant neutral-atom quantum computing. In practice, however, loss is often detected only at readout, leaving its occurrence time and associated error propagation uncertain. Here we introduce \texttt{LA-CNN}, a loss-aware neural decoder that directly infers logical errors from syndromes and delayed erasure heralds, eliminating the need for shot-dependent error-model reconstruction and iterative decoding. In circuit-level simulations of the \bbcode{} bivariate bicycle quantum LDPC code, \texttt{LA-CNN} achieves a per-round, per-logical-qubit error rate of $3.9\times 10^{-8}$ at a physical error rate of $10^{-3}$ with a 60\% loss fraction, outperforming uniform-mixture Relay-BP by a factor of 4.4 and approaching the performance of an oracle decoder with access to exact loss timing. A fixed computational graph enables single-shot decoding of six syndrome rounds on a consumer GPU with a mean latency of $0.249\,\mathrm{ms}$ and a 99th-percentile latency of $0.306\,\mathrm{ms}$. Furthermore, stateless sliding-window inference sustains decoding over 9,216 rounds with constant inference memory and no appreciable degradation in the effective per-round logical error rate. These results demonstrate the potential of learned decoding to reconcile accuracy, predictable latency, and continuous operation in loss-dominated, high-rate quantum error correction.
\end{abstract}

\maketitle

\section{Introduction}
\label{sec:intro}

Reconfigurable neutral-atom arrays offer two complementary opportunities for reducing the resource overhead of fault-tolerant quantum computation: flexible qubit connectivity enables the implementation of high-rate quantum low-density parity-check (qLDPC) codes ~\cite{xu2024constant,pecorari2025qldpc}, while loss-resolving measurements provide additional information about physical faults.
The latter is particularly valuable because leakage errors, including atom loss, account for a substantial fraction of the physical error budget in neutral-atom processors~\cite{cong2022hardware,evered2023high,bluvstein2026neutral}. The benefits of heralding such faults have been demonstrated through mid-circuit erasure conversion~\cite{wu2022erasure,scholl2023erasure,ma2023erasure,zhang2026erasure}. In many practical architectures, however, atom loss is detected only upon readout, leaving its occurrence time uncertain. Under a gate-cancellation model, a single loss herald can correspond to different histories of skipped entangling gates~\cite{perrin2025loss,baranes2026loss,liu2026midswap}, giving rise to conditional error correlations that cannot, in general, be faithfully represented by a standard detector error model (DEM) of independent faults~\cite{liu2026midswap}.

Conventional approaches to erasure and atom loss include circuit-level localization of Rydberg decay errors~\cite{yu2026taming}, syndrome-based inference of qubit loss~\cite{nishio2026inference}, specialized qLDPC erasure decoders~\cite{gokduman2024bpgd,freire2026maxwell}, envelope-MLE decoding~\cite{liu2026midswap}, and decoders that update the error model using loss heralds~\cite{perrin2025loss,perrin2026correlated,murri2026mmm}. For high-rate qLDPC codes, uniform-mixture Relay-BP (UM Relay-BP)~\cite{murri2026mmm} pairs Relay-BP~\cite{muller2025relaybp} with per-shot DEM updates~\cite{baranes2026loss} that uniformly weight the candidate loss locations for each herald. However, such conventional decoders  incur both per-shot DEM reconstruction overhead and data-dependent tail latency from iterative solvers.

Neural decoders can bypass both bottlenecks by executing a forward pass over fixed network weights~\cite{bausch2024alphaqubit}. Recent studies apply them to atom loss either by inferring missing atoms from syndrome histories~\cite{wang2026stgnn} or by using loss-resolving readout directly on fixed-length surface code memories~\cite{bluvstein2026neutral} and logical-teleportation circuits where per-step readout leaves few candidate loss locations~\cite{bonilla2026universal}. However, extending neural decoders to qLDPC codes under delayed erasure remains challenging.

Here we introduce \texttt{LA-CNN}, a loss-aware convolutional neural network decoder that maps syndromes and delayed loss heralds directly to logical-flip predictions. Built on a geometry-aware convolutional backbone~\cite{gu2026cascade}, it projects loss flags onto detector sites in neighboring rounds and propagates loss-conditioned features. In memory decoding, \texttt{LA-CNN} closely tracks the Envelope-MLE baseline on the rotated surface code. On BB72 at physical error rate $p=0.001$ (60\% loss), it reduces the per-round logical error rate (LER) by a factor of 4.4 over UM Relay-BP. On a single NVIDIA RTX~5080 GPU, \texttt{LA-CNN} achieves a sub-millisecond unbatched latency of $0.249\,\mathrm{ms}$ on BB72, running over $360$-fold faster in mean latency and over $1{,}690$-fold faster in P99 latency than single-threaded UM Relay-BP on an AMD EPYC~9B45 CPU. The same architecture also extends via stateless sliding windows~\cite{skoric2023parallel,zhang2026window} to sustain continuous decoding over 9,216 rounds at $p=0.005$ with a stable per-round LER.

The remainder of this paper is organized as follows. Section~\ref{sec:fixed_lacnn} introduces the simulation model, \texttt{LA-CNN} architecture, and memory benchmarks. Section~\ref{sec:speed} evaluates decoding latency and throughput, and Sec.~\ref{sec:streaming} presents the sliding-window streaming decoder and long-horizon stability. Section~\ref{sec:discussion} summarizes our work and discusses future directions.

\begin{figure*}[tb]
    \centering
    \includegraphics{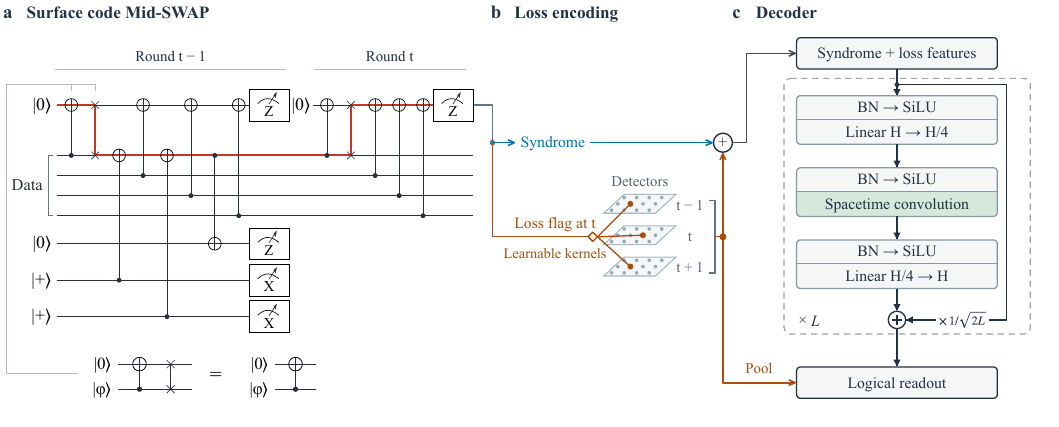}
    \caption{\textbf{Decoding with delayed loss heralds.} (a) Mid-SWAP syndrome-extraction circuit redrawn from Ref.~\cite{liu2026midswap}. The red path follows one surface code atom through two role exchanges. (b) Each plane shows detector sites in one syndrome round. Orange links illustrate how a loss flag at round $t$ is projected onto sites in rounds $t-1$, $t$, and $t+1$, with weights shared by relative offset and site type. (c) Decoder architecture, which adds projected loss features to the syndrome embedding before the trunk and combines trunk outputs with pooled loss features for logical readout.}
    \label{fig:arch}
\end{figure*}

\section{Memory Decoding}
\label{sec:fixed_lacnn}

\subsection{Circuit Simulation and Noise Model}
\label{subsec:stim_loss}
In neutral-atom processors, delayed erasure detection is realized via loss-resolving state-selective readout (SSR)~\cite{bluvstein2026neutral,chow2024circuit}. Each measurement therefore yields one of three outcomes $\{0, 1, \mathrm{Loss}\}$, where $\mathrm{Loss}$ heralds a vacant trap prior to atom replenishment.

Standard \texttt{stim}~\cite{gidney2021stim} supports heralded erasure but does not natively track atom loss across later gates and measurements. We simulate each shot with \texttt{stim-loss}~\cite{stimloss1150loss03} under the gate-cancellation model. A lost atom vacates its trap, skipping subsequent CNOT gates and returning $\mathrm{Loss}$ at the next measurement. Following SWAP-based leakage reduction~\cite{perrin2025loss,yu2026locating}, we use the Mid-SWAP schedule~\cite{liu2026midswap} so that each data--ancilla role swap permutes the paired sites and their occupancy by ideal routing rather than CNOT sequences. Reset operations model atom replenishment and clear the loss flag.

Adapted from circuit-level neutral-atom loss benchmarks, we partition the physical error rate $p$ into $p_{\mathrm{loss}}=\lambda p$ and $p_{\mathrm{Pauli}}=(1-\lambda)p$. Considering $^{87}\mathrm{Rb}$ experiments~\cite{evered2023high,bluvstein2024logical,bluvstein2026neutral}, we adapt $\lambda=0.6$ as a representative baseline loss fraction. Resets and single-qubit gates incur depolarization and loss at rates $p_{\mathrm{Pauli}}$ and $p_{\mathrm{loss}}$. After each entangling gate, two-qubit depolarization at rate $p_{\mathrm{Pauli}}$ precedes independent loss on each atom with probability $1-\sqrt{1-p_{\mathrm{loss}}}$, yielding a total loss probability of $p_{\mathrm{loss}}$ when both atoms are present. Each measurement is preceded by single-qubit depolarization at rate $p_{\mathrm{Pauli}}$, while Mid-SWAP routing and loss-flag readout are ideal.

For a $T$-round memory experiment on $k$ logical qubits ($k=1$ for the surface code and $k=12$ for BB72), we compute the mean logical-qubit error probability $\qbar$ across $N$ independent shots. Following standard quantum error correction (QEC) memory benchmarking conventions~\cite{bausch2024alphaqubit,gu2026cascade}, we convert $\qbar$ into an effective per-round LER given by
\begin{equation}
    \qbar = \frac{1}{kN}\sum_{i=1}^{N} K_i, \qquad
    \mathrm{LER_{round}} = \frac{1 - (1 - 2\qbar)^{1/T}}{2},
    \label{eq:ler_def}
\end{equation}
where $K_i$ is the number of misdecoded logical observables in shot $i$.

\begin{figure*}[t]
    \centering
    \includegraphics{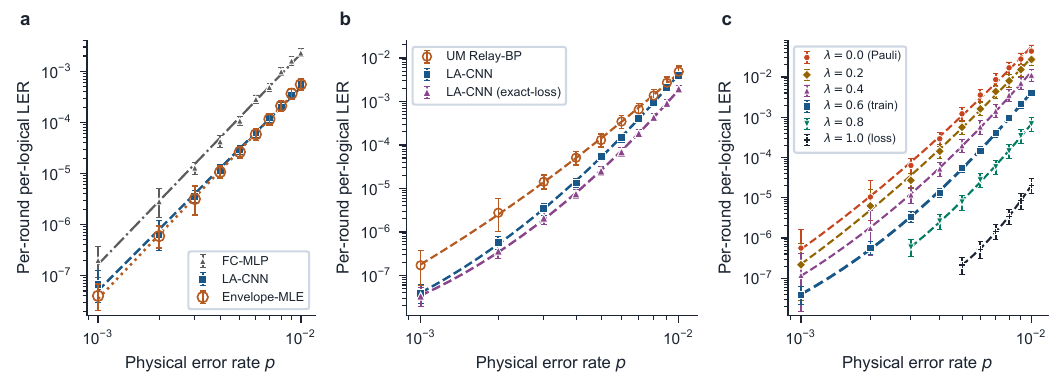}
    \caption{\textbf{$Z$-basis memory decoding.} (a) Surface code LER at $\lambda=0.6$, comparing \texttt{LA-CNN} with Envelope-MLE and a fully connected MLP adapted from Ref.~\cite{bluvstein2026neutral}. (b) BB72 LER at $\lambda=0.6$. The exact-loss CNN additionally receives the exact gate index of each atom loss. (c) Cross-$\lambda$ generalization of the BB72 \texttt{LA-CNN} trained at $p=0.010$ and $\lambda=0.6$.}
    \label{fig:fixed_ler}
\end{figure*}

\subsection{\texttt{LA-CNN} Architecture}
\label{subsec:lacnn_arch}

We train separate \texttt{LA-CNN} models for BB72 (code distance $d=6$) and the rotated surface code ($d=7$). Both use geometry-aware convolutions~\cite{gu2026cascade} and share three design features [Fig.~\ref{fig:arch}(b,c)]. First, a learned convolutional projection maps each loss flag to all detector sites within one round of the herald, using channel-wise weights parameterized by site types and relative spacetime offsets $(\Delta t,\Delta y,\Delta x)$. We add the projected features to the detector embedding.

Second, a trunk of $L=d$ residual bottleneck blocks with batch normalization (BN) integrates these features with the syndrome. The surface code trunk uses $3\times3\times3$ grid convolutions. On BB72, each convolution factors check-to-check message passing across neighboring rounds into check-to-data and data-to-check steps over the six-neighbor bipartite Tanner graph. Each block also retains a per-check self-interaction term.

Third, a latent-parity readout head predicts each logical flip. At each data qubit, it concatenates the trunk features with loss features pooled directly from the initial projection to form bounded local factors. For each logical operator, the head multiplies these factors over its support and feeds the product alongside support-averaged features into a shared multilayer perceptron (MLP) to return a logical-flip logit. In a BB72 ablation, retaining this direct loss-feature path slightly reduced the observed LER.

\subsection{LER Benchmarks}

For the $Z$-basis memory models in Fig.~\ref{fig:fixed_ler}, we train online with an effective batch size of 3,328 at $p_{\mathrm{train}}=0.012$ for the surface code and $p_{\mathrm{train}}=0.010$ for BB72, evaluating the exponential moving average (EMA) checkpoint that achieves the lowest validation binary cross-entropy (BCE). At $\lambda=0.6$, the surface code LER reaches the $10^{-8}$ regime at the lowest measured rate, $p=0.001$ [Fig.~\ref{fig:fixed_ler}(a)]. Log--log linear regressions across $p\in[0.001,0.010]$ give
\begin{align*}
    \mathrm{LER}_{\mathrm{LA\text{-}CNN}} &\propto p^{3.98}, \\
    \mathrm{LER}_{\mathrm{Envelope\text{-}MLE}} &\propto p^{4.17}.
\end{align*}
Both exponents are close to the asymptotic value $(d+1)/2=4$ expected when unheralded Pauli errors coexist with delayed erasure under Mid-SWAP~\cite{liu2026midswap}, consistent with $d=7$. Because finite-$p$ curvature over this range can shift the fitted effective exponents slightly above the asymptotic limit, we use them solely as a reference for comparing decoders.

On BB72 memory at $\lambda=0.6$ [Fig.~\ref{fig:fixed_ler}(b)], \texttt{LA-CNN} consistently achieves a lower LER than UM Relay-BP~\cite{muller2025relaybp,murri2026mmm} across the scanned error rates using identical syndromes and delayed heralds, reaching $3.9\times 10^{-8}$ at $p=0.001$ (a 4.4-fold reduction over UM Relay-BP). To quantify the cost of unknown loss timing, we also compare against an oracle exact-loss CNN, an \texttt{LA-CNN} variant trained with the exact gate index at which each loss occurs. At $p=0.010$, \texttt{LA-CNN} incurs roughly twice the LER of the exact-loss CNN, whereas at $p=0.001$ the two models achieve comparable LERs.

We also evaluate the trained BB72 model across $\lambda$ with fixed weights and BN statistics [Fig.~\ref{fig:fixed_ler}(c)]. At $p=0.010$, the LER decreases monotonically by over three orders of magnitude from pure Pauli errors ($\lambda=0$) to pure loss ($\lambda=1$).

\section{Decoding Latency and Throughput}
\label{sec:speed}

\subsection{Consumer GPU Decoding Speed}
\label{subsec:gpu_speed}

Real-time QEC on neutral-atom arrays requires decoding within a millisecond-scale cycle budget. On a single NVIDIA RTX~5080 GPU, \texttt{LA-CNN} achieves deterministic host-to-host inference by transferring raw measurement and loss-flag bytes once, extracting detector syndromes and loss features in a fused device kernel, and executing the entire forward pass from input ingestion to 12-bit logical-flip predictions inside a static CUDA Graph. For a fixed code geometry and batch size, the forward pass executes an identical sequence of operations regardless of the number of observed loss flags or detection events.

We specialize the BB72 GPU kernels for both low-latency unbatched execution and high-throughput batched inference. At $\mathrm{Batch}=1$, compact 16-row tiles in the check-to-data and data-to-check kernels increase streaming-multiprocessor occupancy, while preconverting trunk weights to 16-bit brain floating point (BF16) eliminates runtime type-casting overhead. At $\mathrm{Batch}=128$, a unified spacetime-batch memory layout eliminates intermediate transposes across all six residual blocks, boundary compression restricts the trunk to the 432 active spacetime check sites so that the kernels skip zero-padded segments, and dual CUDA streams process two 64-shot sub-batches concurrently.

In the unbatched regime, \texttt{LA-CNN} achieves a mean host-to-host latency of $0.249\,\mathrm{ms}$ ($41.6\,\mu\mathrm{s}$ per round) and a P99 latency of $0.306\,\mathrm{ms}$ across 4,096 shots, leaving substantial headroom within a $1\,\mathrm{ms}$ syndrome-extraction cycle. At $\mathrm{Batch}=128$, these optimizations reduce the amortized time to $3.7\,\mu\mathrm{s}$ per round, sustaining over $4.5\times10^4\text{ shots/s}$ for high-throughput batched decoding.

\subsection{Comparison with Conventional Decoder}
\label{subsec:classical_speed}

\begin{figure}[tb]
    \centering
    \includegraphics[width=\columnwidth]{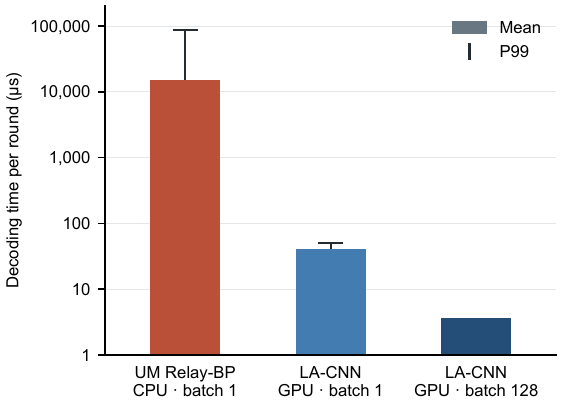}
    \caption{\textbf{BB72 memory decoding speed.} Bars show mean host-to-host decoding time per round on the same 4,096 shots ($p=0.010$, $\lambda=0.6$) for single-threaded UM Relay-BP (AMD EPYC~9B45) and \texttt{LA-CNN} (NVIDIA RTX~5080). UM Relay-BP retains the settings used for the LER benchmark
    in Fig.~\ref{fig:fixed_ler}(b). Upper whiskers indicate the 99th percentile for $\mathrm{Batch}=1$.}
    \label{fig:speed_scaling}
\end{figure}

Benchmarked against single-threaded UM Relay-BP on the same 4,096 BB72 shots using an AMD EPYC~9B45 server CPU (Fig.~\ref{fig:speed_scaling}), \texttt{LA-CNN} overcomes both the mean- and tail-latency bottlenecks of baseline. Single-threaded UM Relay-BP averages $15\,\mathrm{ms}$ per round ($91\,\mathrm{ms}$ per six-round shot), over an order of magnitude slower than a $1\,\mathrm{ms}$ syndrome-extraction cycle, and exhibits a heavy tail with a P99 latency of $517\,\mathrm{ms}$ ($86\,\mathrm{ms}$ per round).

By contrast, \texttt{LA-CNN} at $\mathrm{Batch}=1$ runs over $360$-fold faster than single-threaded UM Relay-BP in mean latency and cuts P99 latency by over $1{,}690$-fold ($0.306\,\mathrm{ms}$ vs.\ $517\,\mathrm{ms}$). The speedup reflects a fundamental difference in decoding workflow. Conventional delayed erasure decoders must reconstruct a per-shot DEM from observed heralds whose cost scales with syndrome complexity, whereas \texttt{LA-CNN} maps raw readout directly to logical-flip predictions through a fixed-depth forward pass.

\section{Streaming Memory Decoding}
\label{sec:streaming}

\subsection{Sliding-Window Architecture}
\label{subsec:window_arch}

\begin{figure*}[t]
    \centering
    \includegraphics{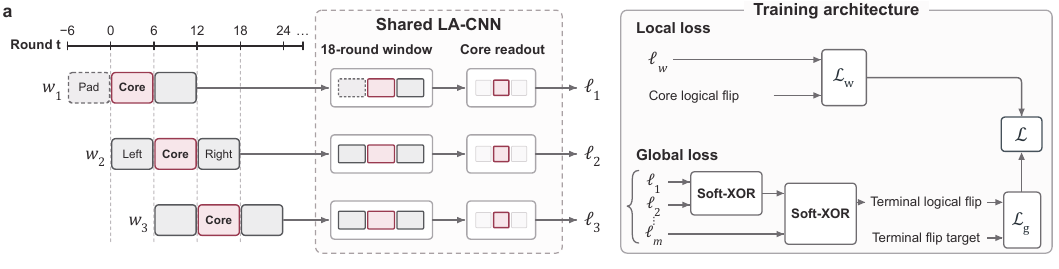}\\[3pt]
    \includegraphics{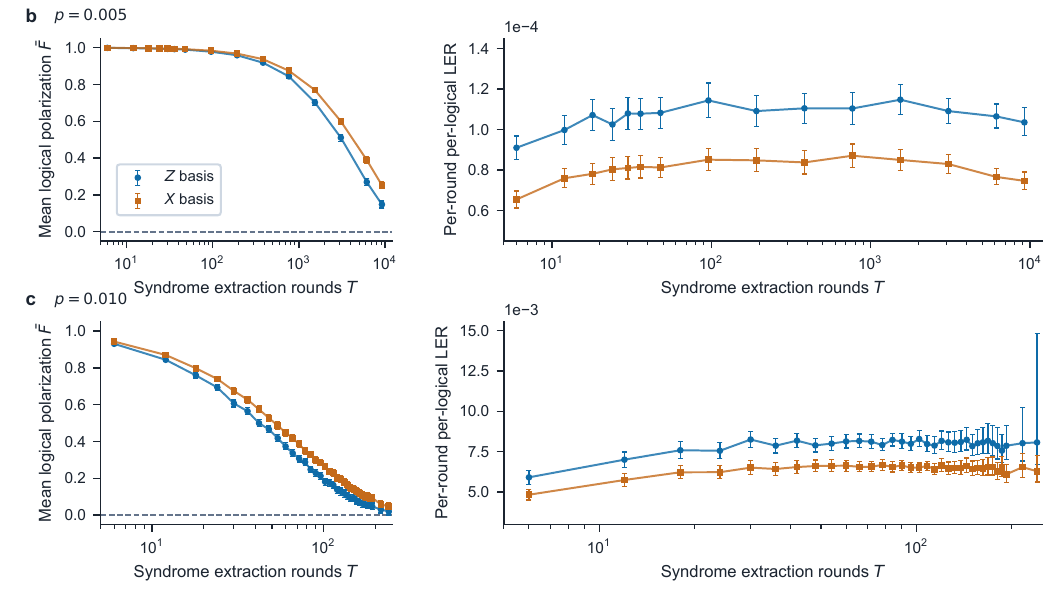}
    \caption{\textbf{Sliding-window decoding of BB72 streaming memory.}
    (a) Streaming training architecture and joint supervision. A shared \texttt{LA-CNN} advances in 6-round strides across 18-round windows to predict core logits $\ell_w$, trained with a weighted sum $\mathcal{L}$ of local ($\mathcal{L}_w$) and Soft-XOR global ($\mathcal{L}_{\mathrm{g}}$) BCE losses.
    (b,c) Mean logical polarization $\bar{F}$ and per-round per-logical LER in the $Z$ and $X$ bases at (b) $p=0.005$ ($T \le 9{,}216$) and (c) $p=0.010$ ($T \le 240$).}
    \label{fig:streaming}
\end{figure*}

Building on windowed decoding~\cite{skoric2023parallel,huang2024sliding,gong2024sliding}
and self-coordinating neural decoding~\cite{zhang2026window}, we apply \texttt{LA-CNN} to overlapping windows of BB72 syndromes and loss heralds [Fig.~\ref{fig:streaming}(a)]. Following the buffering principle of modular decoding~\cite{bombin2023modular},
we flank each six-round core ($d=6$) with six-round left and right
context buffers, allowing later heralds in the right buffer to inform
predictions near the end of the core. For boundary windows, we mask the missing left buffer in the first window and pool the remaining 6--11 core rounds together with terminal readout in the final window.

Once a window's right buffer arrives, the shared backbone and basis-specific readout head ($Z$ or $X$) output 12 per-window logical-flip logits. The decoder thresholds these logits at zero and XOR-accumulates the resulting bits into a 12-bit register, yielding the predicted terminal logical parity after final readout. Because the decoder carries no recurrent hidden state across windows, its inference memory remains constant regardless of record length.

A logical flip near a window seam must be counted exactly once, because assigning it to both adjacent windows cancels under XOR while assigning it to neither yields an incorrect parity. To enforce this consistency, we jointly supervise individual windows and the complete record. For a record partitioned into $m$ windows, Soft-XOR combines the unthresholded logits across all windows for each logical bit~\cite{zhang2026window}. We then define the global loss $\mathcal{L}_{\mathrm{g}}$ as the BCE against the terminal parity bits, and the local loss $\mathcal{L}_w$ for window $w$ as the BCE against the parity change assigned to its core.

With each BCE averaged over the 12 logical bits, the loss for a multi-window record is
\begin{equation}
    \mathcal{L} = m\,\mathcal{L}_{\mathrm{g}} + 0.1\sum_{w=1}^{m}\mathcal{L}_w .
    \label{eq:stream_loss}
\end{equation}
The factor $m$ keeps the relative weights of global and local supervision fixed as record length varies.  At each update, we sum the record losses and divide by the total number of windows. We train online at $p_{\mathrm{train}}=0.010$ ($\lambda=0.6$) on a mix of $Z$- and $X$-basis memory records spanning one to five windows.

\subsection{Long-Horizon Decoding}
\label{subsec:streaming_results}

We evaluate records at multiples of six rounds using the mean logical polarization $\Fbar(T)=1-2\qbar(T)$ and the corresponding effective per-round $\mathrm{LER}=[1-\Fbar(T)^{1/T}]/2$, equivalent to Eq.~\eqref{eq:ler_def} [Fig.~\ref{fig:streaming}(b,c)]. At $p=0.005$, the LER remains of order $10^{-4}$ up to 9,216 rounds. Both bases retain positive mean logical polarization at that endpoint. At $p=0.010$, the effective rate rises slightly between single- and multi-window records, then stays approximately flat over the range where it can be resolved.

The $X$ basis yields a lower effective LER than the $Z$ basis during multi-window operation. In the native logical basis, the last six $Z$ observables involve more physical data qubits than their $X$-basis counterparts. An invertible change of logical basis applied to both predictions and targets preserves every memory block failure, but it can change the per-logical-qubit LER. In streaming, these observables also define the seam targets, so larger supports expose them to more boundary faults and losses.

\section{Discussion}
\label{sec:discussion}

In conclusion, \texttt{LA-CNN} demonstrates that a neural decoding framework can simultaneously deliver high accuracy, predictable sub-millisecond latency, and long-horizon streaming operation for QEC with atom loss. Across code families, it closely tracks the envelope-MLE baseline on the rotated surface code, outperforms UM Relay-BP on BB72 while approaching the exact-loss oracle at low error rates, and generalizes across loss fractions with fixed weights. Rather than rebuilding shot-dependent error models and running variable-length iterative solvers online, \texttt{LA-CNN} learns the loss-aware decoding map offline, enabling real-time BB72 decoding on a consumer GPU with both mean and tail latencies within a millisecond-scale cycle. Extended via stateless sliding windows with joint local--global supervision, it further sustains continuous decoding over thousands of rounds with constant inference memory and a stable effective per-round error rate.

While the present benchmarks assume simulated circuit noise and loss-resolving readout, \texttt{LA-CNN} readily extends to richer experimental signals and hardware-specific noise. In experimental implementations, fluorescence photon counts could be used to estimate soft likelihoods for the two computational states and an empty trap, retaining information discarded by hard thresholding and potentially allowing shorter readout windows. This is analogous to calibrated soft readout from superconducting I/Q signals for computational and leakage states~\cite{bausch2024alphaqubit}. Pretraining on circuit simulations followed by fine-tuning on experimental data further enables the decoder to adapt to realistic device imperfections that resist analytical modeling, including imperfect heralding and correlated non-Pauli noise. Moreover, the network natively outputs continuous logical logits as soft information, providing calibrated confidence scores for postselection.

Beyond quantum memory, \texttt{LA-CNN} can be adapted to dynamic logical circuits. Its sliding-window framework could support causal streaming across active logical operations and mid-circuit measurements. Such decoding could track inter-block correlated errors and time-varying checks in real time to support logical feedforward before scheduled deadlines~\cite{bluvstein2026neutral,bonilla2026universal}.

\noindent\textit{Note.}---During the preparation of this manuscript,
we became aware of concurrent work by Staples et al.~\cite{staples2026neural}
on loss-aware convolutional decoding for surface codes and for the
$[[144,12,12]]$ bivariate bicycle code with a walking syndrome-extraction circuit.

\bibliography{references}

\end{document}